\documentclass[a4paper,11pt]{article}
\usepackage[margin=2.5cm]{geometry}
\usepackage{amsmath,amssymb,amsthm}
\usepackage[hidelinks]{hyperref}
\newtheorem{theorem}{Theorem}
\newtheorem{lemma}{Lemma}

\newcommand{\F}{\mathbb F}

\newcommand{\poly}{\operatorname{poly}}
\newcommand{\polylog}{\operatorname{polylog}}

\title{Enumerating the First \(k\) Primes in Deterministic \(O(k)\) Time}
\author{Xiangle Chen\\{\small Tsinghua University}\\{\small \href{mailto:chenxiangle25@mails.tsinghua.edu.cn}{chenxiangle25@mails.tsinghua.edu.cn}}}
\date{}

\begin{document}
\maketitle

\begin{abstract}
We give a deterministic word-RAM algorithm that lists the primes up to \(n\) in increasing order in \(O(n/\log n)\) worst-case time. Consequently, the first \(k\) primes can be generated in \(O(k)\) total time, with worst-case \(O(1)\) delay between outputs for a requested \(k\) using algorithm-owned buffers. The algorithm starts from Harvey's parity formula for prime enumeration and computes a packed linear syndrome for each small block rather than the full output of the convolutions. Exact prime counts at large-block boundaries certify the sparse decodings and detect the few large blocks in which sparse recovery fails, allowing those blocks to be recomputed directly without locating individual errors.
\end{abstract}

{\small\noindent\textbf{Disclosure.} Language models assisted in developing the algorithm and in drafting and revising this manuscript. The cited multiplication construction is separate prior work.\par}

\section{Introduction}
How much computation is required to write out the first \(k\) primes in order? Because the explicit list contains \(k\) integers, writing the output already takes \(\Omega(k)\) word operations. We show that the primes up to \(n\) can be listed deterministically in optimal \(O(n/\log n)\) worst-case time on a standard word RAM, and hence the first \(k\) primes can be generated in deterministic \(O(k)\) time.

\begin{theorem}\label{th:main}
On a standard word RAM, the primes at most \(n\) can be listed in increasing order by a deterministic algorithm in \(O(n/\log n)\) worst-case time, including preprocessing. Consequently, for a requested \(k\), the first \(k\) primes can be generated in \(O(k)\) total time with \(O(1)\) worst-case delay between outputs using algorithm-owned buffers.
\end{theorem}

Harvey \cite{harvey} obtained a randomized \(O((n/\log n)(\log\log n)^{2+o(1)})\) word bound and a deterministic \(O((n/\sqrt{\log n})(\log\log n)^{1+o(1)})\) word bound by simulating the corresponding multitape Turing machine algorithms. We use his quadratic-form parity identity and his upper bound on the number of short intervals containing many primes, and we build on \cite[Sections~6.3--6.7 and Remark~6.18]{harvey} for slicing convolutions along square residue classes, commuting linear compression with the transforms, and compressing blocks before the inverse transforms. Our adaptations to the word RAM are vertical polynomial packing into a word-sized binary extension field, enumeration of occupied offsets modulo \(B\) for carry-aware horizontal syndrome aggregation, and online left-to-right removal of odd-square multiples \(a^2p\) as large primes are certified. We combine these with certified direct prime enumeration via exact logarithmic-bucket prime counts at large-block boundaries \cite{hkm} (Section~\ref{sec:count}), where a short decoded count on a large block reveals a failed sparse decoding and triggers direct testing of just that affected large block.

The long vertical inverse transforms in Section~\ref{sec:conv} evaluate convolutions over a binary extension field \(K\). Theorem~7.1 of \cite{fft} establishes the existence of formal characteristic-two convolution circuits of size \(O_\alpha(L(\log L)^\alpha)\) for any fixed \(\alpha>1/2\). In Appendix~\ref{app:uniform} we prove Lemma~\ref{lem:uniform}, showing that a topologically ordered, division-free formal \(\F_2\) convolution circuit of size \(O(L(\log L)^{5/8})\) with \(\F_2\) constants can be constructed deterministically in \(O(L\polylog L)\) word operations. Because the circuit computes formal polynomial identities over \(\F_2\), scalar extension allows the same cached once-per-length gate schedule to be evaluated across all channels over \(K\), while Section~\ref{sec:classical} records an \(O((n/\log n)(\log\log n)^7)\) alternative that substitutes classical polynomial multiplication.

In prior work on deterministic prime enumeration, nor \cite[Theorem~1.1]{nor2026} (see also \cite{norblog2026}) achieved \(N(\log\log N)^{1+o(1)}\) bit operations on a multitape Turing machine, which yields
\[
 O((n/\log n)(\log\log n)^{1+o(1)})
\]
word operations via the simulation in \cite[Section~1.3]{harvey} and improves upon our exponent-\(7\) classical alternative. That construction already applied logarithmically binned convolutions to deterministic verification by computing one-sided \(\beta\)-sieve majorants and using mean-square rarity bounds to conservatively mark odd-square-prime blocks of width about \((\log N)^{18}\), while noting in \cite[Section~1.2]{nor2026} that exact counts of odd square-primes in blocks could also serve to certify sparse recovery. Here we realize exact prime counts at large-block boundaries via logarithmic bucketing, combine them with strict-undercount syndrome verification and direct fallback within the time bound, and pair the compressed two-dimensional transforms with word-packed uniform characteristic-two convolution circuits to reach the output-optimal \(O(n/\log n)\) word bound. Independently, Harvey \cite[Section~4]{harveynote2026} suggested applying recent fast multiplication methods to prime enumeration and identified the restricted products as a potential bottleneck, while here we handle the corresponding range constraint \(a\ge 2b\) for \(a^2-2b^2\) by range bisection and compressed 2D transforms.

\paragraph{Model and conventions.}
We work on a standard deterministic word RAM with word length \(\Theta(\log n)\) for the bounded problem up to \(n\), with \(w=\lceil\log_2 n\rceil\) as an effective scale, and word length \(\Theta(\log k)\) bits when generating the first \(k\) primes. Indexed access, bitwise operations, shifts, and word arithmetic (including multiplication and division) take \(O(1)\) time, and constant multiples of \(w\) bits fit in \(O(1)\) words. The output is an explicit array or stream with one word-sized integer per prime, rather than a compressed encoding of prime gaps. Logarithms are base two unless noted otherwise, and bounded input sizes are handled directly.

\section{From quadratic forms to block encodings}
For odd \(u\), let \(h(u)\in\F_2\) be the parity of the total number of representations of \(u\) across the three quadratic forms
\[
 u=a^2+4b^2,\qquad u=a^2+2b^2,\qquad
 u=a^2-2b^2\quad(a\ge 2b),
\]
where \(a\) is positive and odd and \(b\) is positive; set \(h(u)=0\) for even \(u\). Harvey's identity \cite[Theorem 2.6]{harvey} shows that \(h(u)\) equals the parity of the number of representations
\[
 u=a^2p^e,
\]
with \(a\) positive and odd, \(p\) an odd prime, and \(e\ge 1\). In both expressions, representations are counted with multiplicity modulo two, with repeated appearances contributing separately. An odd integer \(u\) has a representation with \(a=1\) and \(e=1\) if and only if \(u\) is an odd prime. Consequently, removing modulo two every representation with \(e\ge 2\) and every representation with \(e=1\) and odd \(a>1\) converts \(h\) into the exact indicator function of the odd primes.

In the algorithm, representations with \(e\ge 2\) and representations \(a^2p\) coming from small odd primes \(p\le\sqrt n\) are removed up front using an initial sieve up to \(\sqrt n\). For primes \(p>\sqrt n\), only \(e=1\) can occur below \(n\), and the first odd-square multiple \(9p\) lies at distance \(8p>8\sqrt n\) ahead of \(p\). By processing large blocks in increasing order and choosing their width \(W\) smaller than \(8\sqrt n\), every source prime \(p>\sqrt n\) is decoded and certified in its own large block well before its forward updates at \(9p,25p,\ldots\) are needed in later large blocks.

We partition the domain into small blocks of \(B\) consecutive positions and large blocks of
\[
 W=\exp\!\big(\Theta(\log w\,\log\log w)\big),\qquad B\mid W,
\]
where the constant in the exponent of \(W\) is chosen sufficiently large. Both \(B\) and \(W\) are chosen as products of initial segments of the odd primes, obtained by taking the longest primorial prefix below the target threshold; the next prime changes the logarithm of the prefix by only a lower-order term. In particular, \(W=w^{\Theta(\log\log w)}=n^{o(1)}\). For the main bound we take
\[
 B=w^{3/4+o(1)},\qquad R=\lceil C_R\log\log w\rceil,
\]
for a sufficiently large constant \(C_R\). In the classical multiplication alternative analyzed in Section~\ref{sec:classical}, we instead take \(B\) to be the largest odd primorial prefix at most \(w/(\log w)^2\) and \(R=\Theta(\log w)\), while keeping \(W\) unchanged. We pad the requested bound to a strictly larger multiple of \(W\), denote this padded endpoint by \(n\), work on the half-open interval \([0,n)\), and discard any primes above the original threshold at the end.

To compress a small block, choose a field \(E\) of characteristic two with \(B\le |E|<2B\) and fix distinct elements \(a_0,\ldots,a_{B-1}\in E\). A binary block \(v=(v_0,\ldots,v_{B-1})\in\F_2^B\) is represented by the \(\F_2\)-linear syndrome
\[
 \sigma(v)=\sum_{j=0}^{B-1}v_j(1,a_j,\ldots,a_j^{2R-1})\in E^{2R},
\]
whose binary representation has \(S=O(R\log B)\) bits. If two distinct blocks of Hamming weight at most \(R\) had the same syndrome, their difference modulo two would be a nonzero vector of weight at most \(2R\) in the right kernel of the Vandermonde matrix with columns \((1,a_j,\ldots,a_j^{2R-1})^{\mathsf T}\). Because any \(2R\) columns of this \(2R\times B\) Vandermonde matrix form an invertible submatrix, no such relation exists, and \(\sigma\) is injective on all blocks of weight at most \(R\).

In both parameter regimes, \(S=O((\log w)^2)=o(w)\), so we can tabulate the sparse inverse on its entire \(2^S=n^{o(1)}\) address space, marking syndromes that do not arise from any block of weight at most \(R\) as missing. When queried on a syndrome, the table decoder returns the unique matching support of size at most \(R\) in increasing order, or the empty list if the entry is marked missing.

This decoder has a one-sided count property that makes exact large-block prime counts sufficient for full certification. Every small block of true weight \(w_i\le R\) is decoded to its exact set of \(w_i\) active positions. A heavy small block of true weight \(w_i>R\) either hits a missing-entry marker and reports \(0\) positions, or else collides with the syndrome of some false block of weight \(r_i\le R\) and reports \(r_i\) positions, some of which may be false. In either case, no small block ever reports more positions than its true weight (\(r_i\le w_i\)), and every heavy small block reports strictly fewer positions than its true weight (\(r_i\le R<w_i\)). Summing over all small blocks inside a large block, the total number of reported positions equals the true number of primes in that large block if and only if no small block in the large block had weight greater than \(R\)—in which case every small block in the large block decoded to its true prime locations without error.

\section{Computing the encodings}\label{sec:conv}
We first describe how to compute the block syndromes of an ordinary convolution between two binary arrays supported on signed or scaled squares, possibly restricted to intervals. The convolution counts representation pairs in bulk: in the unconstrained positive forms, the algorithm operates on packed polynomials and never loops over pairs of squares. Because the syndrome map \(\sigma\) is \(\F_2\)-linear, contributions to the same output small block may be summed modulo two before decoding.

\paragraph{Nonzero input columns.}
For an odd squarefree modulus \(M\), the Chinese remainder theorem implies that the number \(\rho(M)\) of square residue classes modulo \(M\) (including zero) is
\[
 \rho(M)=\prod_{p\mid M}\frac{p+1}{2}.
\]
When \(M=\prod_{3\le p\le z}p\) is an odd primorial prefix, the prime number theorem gives \(\log M=\Theta(z)\) and \(\pi(z)=\Theta(z/\log z)=\Theta(\log M/\log\log M)\), while \(\prod_{3\le p\le z}(1+1/p)=\Theta(\log z)\). Consequently,
\[
 \frac{\rho(M)}{M}
 =2^{-\pi(z)+1}\prod_{3\le p\le z}\left(1+\frac{1}{p}\right)
 =\exp\!\left(-\Theta\!\left(\frac{\log M}{\log\log M}\right)\right).
\]
Multiplication by a fixed integer, reflection, or translation permutes or collapses residue classes and therefore cannot increase the number of occupied classes modulo \(M\). We choose the constant in the exponent of \(W\) large enough that \(\rho(W)/W=O(w^{-D})\) for a sufficiently large fixed \(D\). For the small-block modulus \(B=w^{3/4+o(1)}\), the same estimate gives
\[
 \frac{\rho(B)}{B}=\exp\!\left(-\Theta\!\left(\frac{\log w}{\log\log w}\right)\right).
\]
This factor is \(o((\log w)^{-a})\) for every fixed \(a>0\).

\paragraph{Vertical evaluation.}
Write each index \(x\in[0,n)\) as \(x=uW+v\) with row \(u\ge 0\) and column \(0\le v<W\). Within a fixed column \(v\), pack \(b=\lfloor w/2\rfloor\) consecutive vertical rows \(u=pb+d\) (\(0\le d<b\)) as the coefficients of a polynomial in \(Y\) of degree less than \(b\). We represent each package as an element of the field \(K=\F_2[Y]/(g(Y))\), where \(g\in\F_2[Y]\) is irreducible of degree \(m=w+O(1)\). Because the product of two packages in \(\F_2[Y]\) has degree at most \(2b-2<m\), multiplying them in \(K\) computes their exact polynomial product in \(\F_2[Y]\) without reduction wrap-around modulo \(g\). Each occupied column \(v\) is now represented as a polynomial in a second variable \(Z\), indexed by the vertical package number \(p\).

We construct the irreducible polynomial \(g\) deterministically in \(\poly(w)\) time \cite{shoup}. To find a primitive element \(q\in K^\times\), we factor \(2^m-1\) by trial division and search the set of nonzero polynomials of degree at most \(\lfloor m/2\rfloor\). By the dimension formula for linear subspaces over \(\F_2\), the \((\lfloor m/2\rfloor+1)\)-dimensional space of polynomials of degree at most \(\lfloor m/2\rfloor\) intersects its image under multiplication by any \(a\in K^\times\) nontrivially, so every element of \(K^\times\) is a quotient of two nonzero polynomials from this set, and the set generates \(K^\times\). For each distinct prime divisor \(\ell\) of \(2^m-1\), we find a generator in this set whose order contains the full \(\ell\)-power dividing \(2^m-1\) and raise it to the complementary cofactor; multiplying these prime-power components yields a primitive root \(q\). This preparation takes \(O(2^{m/2}\poly(w))=n^{1/2+o(1)}\) time. Once \(g\) is fixed, addition and multiplication in \(K\) take \(O(1)\) word operations: we split each element into a constant number of chunks of \(\delta w\) bits and tabulate all pairwise carryless chunk products and the reductions modulo \(g\) of chunks at each bit alignment. Choosing a sufficiently small constant \(\delta>0\) keeps the table construction cost in \(o(n/w)\).

Let \(L=\Theta(n/(Ww))\) be a power of two large enough to accommodate the sum of vertical package indices in the product of two columns, including padding. We evaluate each occupied column polynomial at the \(L\) geometric points \(q^0,q^1,\ldots,q^{L-1}\in K\). Bluestein's identity
\[
 q^{ij}=q^{\binom{i+j}{2}-\binom{i}{2}-\binom{j}{2}}
\]
reduces geometric evaluation of a length-\(L\) polynomial to a single convolution of length \(O(L)\) over \(K\). Because at most \(\rho(W)\) columns are occupied in each input array, we initialize only those columns by enumerating the relevant square indices \(x=uW+v\), mapping \(v\) to its compressed column index via a table of size \(W=n^{o(1)}\), and setting the corresponding bit \(Y^d\) in package \(p=\lfloor u/b\rfloor\). No dense \(n\)-bit array is ever allocated or scanned. Using Cantor--Kaltofen multiplication \cite{ck} for the forward transforms across the \(O(\rho(W))\) occupied columns takes \(O(\rho(W)L\log L\log\log L)=O((n/w)w^{-D}\log n\log\log n)=o(n/w)\) word operations.

\paragraph{Horizontal products with the correct carry.}
Fix an evaluation point \(q^i\) and write the left and right column coordinates as \(v=Bj+r\) and \(v'=Bj'+s\), with \(0\le j,j'<J=W/B\) and \(0\le r,s<B\). Adding column offsets gives
\[
 v+v'=B(j+j'+c_{r,s})+t,\qquad
 c_{r,s}=\mathbf{1}_{\{r+s\ge B\}}\in\{0,1\},\qquad
 t=(r+s)\bmod B.
\]
Thus pairs with \(r+s<B\) contribute to horizontal small block \(j+j'\), whereas pairs with \(r+s\ge B\) carry into horizontal small block \(j+j'+1\); in both cases the within-block offset is \(t=(r+s)\bmod B\).

Let \(w_{t,\nu}\in\F_2\) (\(0\le\nu<S\)) denote the \(\nu\)-th bit of the binary representation of the syndrome weight \((1,a_t,\ldots,a_t^{2R-1})\in E^{2R}\). Because vertical packing into \(K\) and evaluation at \(q^i\) are \(\F_2\)-linear maps applied identically to every column, \(\F_2\)-linear combinations across columns commute with the vertical transform; the field \(E\) supplies binary masks \(w_{t,\nu}\in\{0,1\}\) and does not need to be embedded into \(K\). For each occupied left offset \(r\in[0,B)\), each syndrome bit \(\nu\in[0,S)\), and each carry bit \(c\in\{0,1\}\), we visit the at most \(\rho(W)\) occupied right columns \((j',s)\) satisfying \(c_{r,s}=c\), multiply their evaluated \(K\)-entries by \(w_{(r+s)\bmod B,\,\nu}\), and sum into a right array indexed by \(j'\in[0,J)\). We then convolve this right array with the left array for offset \(r\) over \(K\) (shifting the \(c=1\) product by one horizontal small block) and accumulate the result into an unfolded horizontal block index \(j''\in[0,2J)\). Both halves of the horizontal convolution are retained until after vertical interpolation.

There are at most \(\rho(B)\) occupied left offsets \(r\). Using Cantor--Kaltofen multiplication of length \(O(J)\) over \(K\), the total horizontal work across all \(L\) evaluation points is
\[
 O\big(LS\rho(B)(\rho(W)+J\log J\log\log J)\big).
\]
Since \(LJ=\Theta(n/(Bw))\), the first term is \(O((n/w)S\rho(B)w^{-D})=o(n/w)\) for large \(D\), and the second term is
\[
 O\!\left(\frac{n}{w}\cdot\frac{\rho(B)}{B}\cdot S\log J\log\log J\right)
 =\frac{n}{w}(\log w)^{O(1)}\exp\!\left(-\Theta\!\left(\frac{\log w}{\log\log w}\right)\right).
\]
Because \(\rho(B)/B\) absorbs every fixed power of \(\log w\), this horizontal cost is \(o(n/w)\), and remains \(o(n/w)\) after multiplication by \(O(\log w)\).

\paragraph{Vertical interpolation and layout transpose.}
The horizontal stage produces \(O(JS)\) sequences of length \(L\), one for each unfolded small-block index \(j''\in[0,2J)\) and syndrome bit \(\nu\in[0,S)\), evaluated at the shared points \(q^0,\ldots,q^{L-1}\). To interpolate a polynomial \(P(Z)=\sum_{p=0}^{L-1}C_p Z^p\in K[Z]\) from \(y_i=P(q^i)\), define
\[
 G(Z)=\prod_{i=0}^{L-1}(Z-q^i),\qquad
 H(t)=t^L G(1/t)=\prod_{i=0}^{L-1}(1-q^i t),\qquad
 d_i=\frac{y_i}{G'(q^i)}.
\]
Lagrange interpolation in partial-fraction form gives
\[
 \frac{P(Z)}{G(Z)}=\sum_{i=0}^{L-1}\frac{d_i}{Z-q^i}.
\]
Substituting \(Z=1/t\), multiplying both sides by \(H(t)=t^LG(1/t)\), canceling the resulting common factor \(t\), and expanding \((1-q^i t)^{-1}=\sum_{j\ge 0}q^{ij}t^j\) as a formal power series in \(t\), we compare coefficients through degree \(L-1\) to obtain
\[
 t^{L-1}P(1/t)
 =H(t)\sum_{i=0}^{L-1}\frac{d_i}{1-q^i t}
 \equiv H(t)\sum_{j=0}^{L-1}\Big(\sum_{i=0}^{L-1}d_i q^{ij}\Big)t^j \pmod{t^L}.
\]
For each channel, the inner sums form one geometric evaluation of the polynomial \(\sum_{i<L}d_i Z^i\) via Bluestein's identity, and the outer multiplication by \(H(t)\) modulo \(t^L\) is a second convolution of length \(L\) over \(K\).

The polynomials \(G(Z)\) and \(H(t)\), the derivative weights \(1/G'(q^i)\), and the Bluestein powers \(q^{\pm\binom{i}{2}}\) depend only on the transform length \(L\); they are computed once per length in \(O(L\poly(w))\) time using a product tree and fast multipoint evaluation. By Lemma~\ref{lem:uniform}, a topologically ordered division-free formal \(\F_2\) convolution circuit of size \(O(L(\log L)^{5/8})\) is also generated once for length \(L\) in \(O(L\polylog L)\) word operations. Because \(L=O(n/(Ww))\) and \(W=w^{\Theta(\log\log w)}\) exceeds every fixed power of \(w\), all once-per-length preparation costs \(o(n/w)\). Extending scalars from \(\F_2\) to the characteristic-two field \(K\) allows the same gate list to evaluate formal convolution over \(K\) in \(O(1)\) word operations per gate. Across all \(O(JS)\) channels, the per-channel circuit evaluations therefore cost
\[
 O\!\left(JS\cdot L(\log L)^{5/8}\right)
 =O\!\left(\frac{n}{w}\frac{S}{B}w^{5/8}\right)
 =O\!\left(\frac{n}{w^{9/8-o(1)}}\right)
 =o(n/w).
\]
In the classical alternative of Section~\ref{sec:classical}, the same interpolation identity is evaluated using standard fast polynomial multiplication with modified small-block parameters.

After interpolation, each channel \((j'',\nu)\) holds vertical packages
\[
 C_{p,j'',\nu}(Y)=\sum_{d=0}^{2b-2}\gamma_{p,d,j'',\nu}Y^d\in K.
\]
Because \(Y^b\) in package \(p-1\) represents the same vertical row \(pb\) as \(Y^0\) in package \(p\), we unpack the vertical column by XORing the high \(b-1\) bits of package \(p-1\) into the low \(b-1\) bits of package \(p\):
\[
 \tilde\gamma_{pb+d,\,j'',\,\nu}
 =\gamma_{p,d,j'',\nu}\oplus\gamma_{p-1,d+b,j'',\nu}
 \qquad(0\le d<b),
\]
using a constant number of shifts and XORs per package. We then fold the horizontal width-\(W\) overflow into the next vertical row: since \(W=BJ\), an unfolded small-block index \(j''=j+J\) (\(0\le j<J\)) represents column offset \(Bj\) in the next row \(u+1\) without altering the within-block offset modulo \(B\). Setting
\[
 \sigma_\nu(u,j)=\tilde\gamma_{u,j,\nu}\oplus\tilde\gamma_{u-1,j+J,\nu}
 \qquad(0\le j<J,\ 0\le\nu<S)
\]
completes the syndrome bit \(\nu\) for small block \(j\) of row \(u\).

At this point, for each bit channel \(\nu\) and horizontal small block \(j\), the vertical bits \(\sigma_\nu(u,j)\) of consecutive rows \(u\) are packed into words. We transpose this layout in two steps so that all \(S\) bits of each small block's syndrome occupy contiguous bit positions. First, for each bit channel \(\nu\), we partition the \(u\times j\) matrix into square tiles of side \(w_0\), where \(w_0\) is the largest power of two at most the effective word length in bits, and transpose each tile to convert vertical packs of \(w_0\) rows into horizontal packs of \(w_0\) consecutive small blocks. Second, for each row \(u\) and group of \(w_0\) small blocks, we pad \(S\) to the next power of two and transpose the \(S\times w_0\) bit-plane tile. Both power-of-two bit-matrix transposes are realized by swapping the row and column fields of a linear bit address via \(O((\log w)^2)\) adjacent address-bit exchanges, each taking \(O(1)\) mask and shift operations per word. The total layout transpose cost is \(O((nS/(Bw))(\log w)^2)=o(n/w)\), leaving the \(S\)-bit syndromes of each large block stored in increasing block order, packed several per word.

\paragraph{The restricted difference.}
For the third quadratic form \(u=a^2-2b^2\) with \(a\ge 2b\), the constraint \(a\ge 2b\) and \(u<n\) imply \(4b^2\le a^2<2n\). We compare \(a^2\) against \(4b^2\) to enforce the inequality, while placing the contributing right-hand terms at \(-2b^2\). Recursively bisect the comparison interval for \(a^2\) and \(4b^2\). At each split, pairs with \(a^2\) in the upper half-interval and \(4b^2\) in the lower half-interval automatically satisfy \(a\ge 2b\); their contribution to \(a^2-2b^2\) is computed by an ordinary convolution of the \(a^2\) indicator on the upper half with the reflected \(2b^2\) indicator on the lower half. We recurse on pairs where \(a^2\) and \(4b^2\) lie in the same half-interval, stopping at interval width \(H_0\asymp n/w^4\) after \(O(\log w)\) recursion levels. Any remaining pair in a leaf interval satisfies \(0\le a^2-4b^2=(a-2b)(a+2b)\le H_0\); for each odd \(a=O(\sqrt n)\) there are \(O(1+\min(a,H_0/a))\) admissible values of \(b\), so all leaf pairs are enumerated and toggled directly in \(O(\sqrt n+H_0\log n)=o(n/w)\) time.

At each of the \(O(\log w)\) recursion levels, the active coordinate intervals have total width \(O(n)\), and the relevant squares are bucketed into their subintervals in \(O(\sqrt n)\) time by integer indexing. Translate each input by a multiple of \(W\) to use nonnegative local indices; this preserves the residue classes modulo \(W\) and \(B\). After convolution, translate the output back and XOR only its \(O(H)\)-width interval into the global encodings, where \(H\) is the node width. Discard positions outside \([0,n)\) and pad each local vertical transform length to the next power of two. Because every internal node has width \(\Omega(n/w^4)\gg W\), padding by \(W\) adds a negligible overhead. Summing the forward, horizontal, and vertical interpolation bounds across the intervals of each level and multiplying by \(O(\log w)\) keeps the total work in \(o(n/w)\) in the sharp regime. Section~\ref{sec:classical} accounts for the classical inverse transforms. Across the entire recursion tree, only \(O(\log n)\) distinct power-of-two transform lengths \(L\le O(n/(Ww))\) occur; preparing their shared interpolation polynomials and multiplication circuits once per length takes \(O(L\poly(w)\log n)=o(n/w)\) time because \(W\) grows faster than any fixed power of \(w\). Summing the syndromes of the three forms yields the encoded array for \(h\).

\section{Corrections, decoding, and verification}
We begin by finding all primes up to \(\sqrt n\) and sieving the initial prefix of length \(O(\sqrt n+W)\)—extending through the entire large block that contains \(\sqrt n\)—using an ordinary sieve in \(o(n/w)\) time, and initialize the output list with the sorted primes from this sieved prefix. For every odd prime \(p\le\sqrt n\), we toggle out of the syndrome array all representations \(a^2p^e<n\) with \(e\ge 2\) and all representations \(a^2p<n\) with \(e=1\) and odd \(a>1\). In addition, for any prime \(p>\sqrt n\) discovered by the initial sieve inside the prefix through the large block containing \(\sqrt n\), we immediately apply its scheduled toggles at \(9p,25p,\ldots<n\). Each representation \(u=a^2p^e\) is charged once: if an integer admits multiple representations, its syndrome is toggled once for each representation, matching the parity identity for \(h(u)\). Because syndromes are packed in words, a single toggle XORs a precomputed \(S\)-bit weight into the target small block in \(O(1)\) word operations.

The total number of representations with \(e\ge 2\) is at most \(\sum_{p\le\sqrt n}\sum_{e\ge 2}\sqrt{n/p^e}=O(\sqrt n\log n)\). The number of representations with \(e=1\) and odd \(a\ge 3\) is at most
\[
 \sum_{3\le a\le\sqrt n}\pi(n/a^2)=O(n/w),
\]
obtained by bounding \(\pi(n/a^2)=O(n/(a^2w))\) for \(a\le n^{1/4}\) and \(\pi(n/a^2)\le n/a^2\) for \(a>n^{1/4}\).

We then sweep the remaining large blocks \(I_i=[iW,(i+1)W)\) in increasing order. Above \(\sqrt n\), no representation with \(e\ge 2\) can occur below \(n\). Whenever a prime \(p>\sqrt n\) is certified in the current large block, its odd-square multiples \(a^2p\) for odd \(a\ge 3\) begin at \(9p\), which lies at distance \(9p-p=8p>8\sqrt n>W\) ahead of \(p\) and therefore falls strictly in later large blocks. By induction on the already certified large blocks, when the sweep reaches \(I_i\), every composite representation \(a^2p^e\in I_i\) has already been toggled out of the syndromes in \(I_i\). Thus the syndromes in \(I_i\) are the exact syndromes of the odd-prime indicator on \(I_i\).

Within \(I_i\), we scan the packed syndrome words using word masks or a small subword lookup table to extract the nonzero syndromes and query the sparse-decoder table on each nonzero syndrome. Because a small block has a nonzero syndrome only if it contains at least one odd prime, at most \(\pi(n)=O(n/w)\) decoder lookups occur over the entire run. If a small block in \(I_i\) has true prime count \(w_j\le R\), the table returns its exact \(w_j\) prime locations. If a small block is heavy (\(w_j>R\)), its syndrome either misses the table and returns \(0\) locations (including when a heavy block happens to have a zero syndrome, which is skipped and likewise contributes \(0\)), or else collides with the syndrome of some vector of weight \(r_j\le R\) and returns \(r_j\) locations that may include composite numbers. Even in the collision case, the decoder reports only \(r_j\le R<w_j\) positions, creating a strict undercount \(w_j-r_j\ge 1\). Because no small block can report more positions than its true prime count, the total number of positions reported across \(I_i\) equals the exact number of primes in \(I_i\) (computed in Section~\ref{sec:count}) if and only if no small block in \(I_i\) had more than \(R\) primes.

If the reported count for \(I_i\) matches its exact prime count, every small block in \(I_i\) decoded without error, and the reported positions are certified as the primes in \(I_i\). If the reported count is smaller than the exact count, we discard the entire tentative list of reported positions for \(I_i\) without applying any updates from it, and instead test each integer in \(I_i\) individually using the deterministic AKS primality test \cite{aks}. Only after the true primes \(p\in I_i\) have been certified—either by the count match or by the AKS fallback—do we append them to the output list and apply their forward toggles at \(9p,25p,\ldots<n\).

To bound the total cost of the AKS fallback, we apply Harvey's short-interval estimate \cite[Theorem 8.2]{harvey} with \(y=\sqrt n\). Since \(B\mid W\) and \(W\mid n\), the small blocks form \(n/B\) aligned intervals of length \(B\) partitioning \([0,n)\). Theorem~8.2 of \cite{harvey} bounds the number of aligned length-\(B\) blocks that contain at least \(R\) square-\(y\)-rough integers (positive integers whose prime factorizations have even exponents at all primes \(p\le y\), with no restriction on primes exceeding \(y\)). With \(y=\sqrt n\), every prime in \((\sqrt n,n)\) is square-\(\sqrt n\)-rough, so any small block containing more than \(R\) primes above \(\sqrt n\) is counted among these heavy blocks. The size hypothesis \(R^4\log(5B)\log(4R^2\log(5B))=o(\log n)\) of \cite[Theorem 8.2]{harvey} holds in both parameter regimes, so in the sharp regime (with the classical bound given in Section~\ref{sec:classical}) the number of small blocks containing more than \(R\) primes above \(\sqrt n\) is at most
\[
 O\!\left(\frac{n}{B}
 \left(\frac{O(\log(R^2\log B))B}{\log n}\right)^R\right)
 \le \frac{n}{w^{(C_R/4-o(1))\log\log w}}.
\]
Because the initial prefix through the large block containing \(\sqrt n\) is handled directly by the ordinary sieve, every later large block sent to the AKS fallback contains at least one heavy small block entirely above \(\sqrt n\). Testing one failed large block with AKS takes \(W\poly(w)\) time; choosing \(C_R\) sufficiently large relative to the constant defining \(W=w^{\Theta(\log\log w)}\) makes the total AKS fallback time \(o(n/w)\) in this regime. Section~\ref{sec:classical} gives the corresponding bound for classical multiplication. No unproved assumption on prime gaps or short-interval prime counts is needed for correctness or for the worst-case running time.

\section{Exact prime counts at all large-block boundaries}\label{sec:count}
To verify the sparse decodings in each large block, it suffices to compute the exact number of integers up to each boundary \(x=iW-1\ge\sqrt n\) that are not divisible by any prime at most \(\sqrt n\). This count equals \(1+\pi(x)-\pi(\sqrt n)\), and taking differences between consecutive boundaries gives the exact number of primes in each large block above \(\sqrt n\). By inclusion--exclusion over the primes up to \(\sqrt n\), the count for a prefix \(x\) is
\[
 \sum_{kd\le x}\mu(d),
\]
where \(k\) ranges over positive integers and \(d\) ranges over squarefree products of primes not exceeding \(\sqrt n\). Following the logarithmic bucketing method of \cite{hkm}, we evaluate a single polynomial product that approximates these sums for all prefixes simultaneously, and then apply exact pair-by-pair corrections in a narrow window above each boundary \(x\).

Let \(T=\lfloor n/w^c\rfloor\) for a sufficiently large fixed constant \(c\). For each positive integer \(u\), we define a nondecreasing integer bucket index \(f(u)\) satisfying
\[
 |f(u)-T\log_2 u|\le 2,\qquad f(1)=0.
\]
To compute \(f(u)\) deterministically with guaranteed monotonicity, write \(u=2^j v\) with \(j\ge 0\) and \(1\le v<2\), and approximate \(\ln v\) by truncating the series
\[
 \ln v=2\sum_{i\ge 0}\frac{1}{2i+1}\left(\frac{v-1}{v+1}\right)^{2i+1}
\]
after \(O(w)\) terms. Divide this truncated sum by a rational approximation to \(\ln 2\) (precomputed once per run to \(O(w)\) bits of precision by evaluating the same truncated series at \(v=2\)), cap the resulting fractional estimate at \(1\), add \(j\), multiply by \(T\), and take the floor. Because the truncated series is strictly increasing in \(v\) on \([1,2)\) and capping at \(1\) cannot exceed the value \(j+1\) at the start of the next octave, \(f(u)\) is nondecreasing across all \(u\ge 1\). Since \((v-1)/(v+1)\le 1/3\), \(O(w)\) terms suffice to keep the pre-rounding error below \(1\) after scaling by \(T\), and all rational operations for a single evaluation take \(\poly(w)\) bit operations.

Under this map, a pair \((k,d)\) is placed at the approximate bucket index \(f(k)+\sum_{p\mid d}f(p)\). We form the truncated polynomial product
\[
 \left(\sum_{1\le k\le 2n}z^{f(k)}\right)
 \prod_{p\le\sqrt n}\big(1-z^{f(p)}\big)
 \pmod{z^{M+1}},\qquad M=\lceil T\log_2 n\rceil+O(w).
\]
Rather than iterating over all \(k\le 2n\), the coefficients of the first factor are found in \(O(Tw\poly(w))\) time by binary-searching the monotone transitions of \(f(k)\) for each bucket degree up to \(M\). The second factor is computed by summing the formal logarithms \(-\sum_{r\ge 1}z^{r f(p)}/r\) over \(p\le\sqrt n\) (each prime contributes at most \(O(w)\) powers below \(M+1\)) and taking the formal exponential via Newton iteration \cite{gg}. We carry out these formal power-series operations modulo an \(O(w)\)-bit prime \(P>4n\), which exceeds both the truncation degree \(M+1\) (so \(1,2,\ldots,M\) are invertible modulo \(P\)) and the final exact prefix counts. Such a prime \(P\) can be found deterministically in \(n^{0.525}\poly(w)\) worst-case time by testing successive integers above \(4n\) with the AKS algorithm \cite{aks} and invoking the prime-gap bound of Baker, Harman, and Pintz \cite{bhp}. Using classical fast polynomial multiplication over \(\F_P\) \cite{gg}, the formal exponential and product over \(O(Tw)\) coefficients take \(O(Tw\poly(w))=O((n/w^c)\poly(w))=o(n/w)\) word operations once \(c\) is chosen sufficiently large.

To extract the count at a large-block boundary \(x=iW-1\), we start from the prefix sum of the product's coefficients through degree \(f(x)+C_0 w\), where \(C_0\) is a sufficiently large constant. Because \(f(p)\ge T\log_2 p-2\ge T-2\) for every prime \(p\), any pair \((k,d)\) whose bucket index \(f(k)+\sum_{p\mid d}f(p)\) is at most \(f(x)+C_0 w\le M\) can have at most \(O(w)\) prime factors \(p\mid d\). Consequently, its bucket index differs from \(T\log_2(kd)\) by at most \(O(w)\). A true pair also has \(O(w)\) prime factors, since \(2^{\omega(d)}\le d\le kd\le n\). Choosing \(C_0\) large enough guarantees that every true pair with \(kd\le x\) has bucket index at most \(f(x)+C_0 w\) and is included in the initial prefix sum. Conversely, for large \(n\), any included pair satisfies \(kd\le 2n\), and if \(kd>x\), then \(\log_2(kd)-\log_2 x=O(w/T)\), which forces \(kd\) to lie in the short correction window \((x,x+D_0]\) of width \(D_0=O(nw/T)=O(w^{c+1})=\poly(w)\).

For each integer \(m\in(x,x+D_0]\), we enumerate its squarefree divisors \(d\) composed of primes at most \(\sqrt n\); for each such divisor, we set \(k=m/d\), compute \(f(k)+\sum_{p\mid d}f(p)\), and subtract \(\mu(d)\) from the prefix sum for \(x\) if and only if this bucket index is at most \(f(x)+C_0 w\). After all integers in \((x,x+D_0]\) are processed, the corrected value in \(\F_P\) lies in \([0,n]\) and equals the exact inclusion--exclusion sum \(\sum_{kd\le x}\mu(d)\).

To avoid factoring integers in the correction windows from scratch, we sieve the correction windows across all \(O(n/W)\) large-block boundaries simultaneously. For each window offset \(1\le h\le D_0\), consider the arithmetic progression \(m_i=iW-1+h\) for \(1\le i\le n/W\). For each prime \(p\le\sqrt n\), if \(p\nmid W\) then \(p\mid m_i\) along a single residue class of indices \(i\bmod p\); if \(p\mid W\), then \(p\mid m_i\) either for all \(i\) or for none. Recording the distinct prime factors \(p\le\sqrt n\) of every \(m_i\) and generating its eligible squarefree divisors \(d\mid m_i\) produces at most \(\tau(m_i)\) divisors at index \(i\), where \(\tau(m)\) is the full divisor function. For \(m\le 2n\), pairing complementary divisors \(d\) and \(m/d\) gives \(\tau(m)\le 2\sum_{d\le\sqrt{2n},\,d\mid m}1\). For each divisor \(d\le\sqrt{2n}\), the congruence \(iW-1+h\equiv 0\pmod d\) has either no solution or a single residue class modulo \(d/\gcd(d,W)\), so the number of indices \(1\le i\le n/W\) for which \(d\mid m_i\) is at most
\[
 \left\lceil\frac{n/W}{d/\gcd(d,W)}\right\rceil
 \le 1+\frac{n}{W}\frac{\gcd(d,W)}{d}.
\]
Summing over \(d\le\sqrt{2n}\) and using the identity \(\gcd(d,W)=\sum_{e\mid d,\,e\mid W}\varphi(e)\) bounds the total number of divisor and prime-factor records for a single offset \(h\) by
\[
\begin{aligned}
 &O\!\left(\sqrt n+\frac{n}{W}\sum_{d\le\sqrt{2n}}\frac{\gcd(d,W)}{d}\right)\\
 &\quad=O\!\left(\sqrt n+\frac{n}{W}\sum_{e\mid W}\varphi(e)\sum_{q\le\sqrt{2n}/e}\frac{1}{eq}\right)\\
 &\quad=O\!\left(\sqrt n+\frac{n}{W}\tau(W)\log n\right).
\end{aligned}
\]
Each record or divisor evaluation takes \(\poly(w)\) bit operations, \(\tau(W)=W^{o(1)}\), and \(D_0=\poly(w)\). Because \(W=w^{\Theta(\log\log w)}\) grows faster than every fixed power of \(w\), multiplying by the \(D_0\) offsets gives a total correction time of \(O(D_0(\sqrt n+(n/W)W^{o(1)}\log n)\poly(w))=o(n/w)\).

\section{Classical multiplication alternative and prime streaming}\label{sec:classical}
To obtain an alternative bound using only classical polynomial multiplication in place of Lemma~\ref{lem:uniform}, we keep the large-block width
\[
 W=\exp(\Theta(\log w\log\log w))
\]
and all stages of the algorithm unchanged, but replace the circuit-based vertical inverse transforms in Section~\ref{sec:conv} with Cantor--Kaltofen polynomial multiplication \cite{ck} and adjust the small-block parameters to balance the classical transform overhead against the syndrome compression ratio.

Choose \(B\) to be the largest odd primorial prefix not exceeding \(w/(\log w)^2\), and set
\[
 R=\lceil C_R\log w\rceil
\]
for a sufficiently large constant \(C_R\). By the prime number theorem, the next prime after the primorial prefix is \(O(\log w)\), so \(B=\Omega(w/(\log w)^3)\) and hence
\[
 \frac{w}{B}=O\big((\log w)^3\big).
\]
The syndrome bit-length is now
\[
 S=O(R\log B)=O\big((\log w)^2\big).
\]
Since \((\log w)^2=o(w)\), the table size \(2^S=2^{O((\log w)^2)}=n^{o(1)}\) remains subpolynomial in \(n\). We therefore use the same precomputed sparse inverse lookup table as in Section~2, giving \(O(1)\)-time decoding per nonzero small block and the same one-sided count guarantee.

With \(B\le w/(\log w)^2\) and \(R=\Theta(\log w)\), the size hypothesis \(R^4\log(5B)\log(4R^2\log(5B))=o(\log n)\) of Harvey's short-block bound \cite[Theorem 8.2]{harvey} continues to hold, and the base inside the \(R\)-th power of that estimate is
\[
 \frac{O(\log(R^2\log B))B}{\log n}
 =O\!\left(\frac{\log\log w}{(\log w)^2}\right)
 \le\frac{1}{\log w}
\]
for large \(n\). Raising this base to \(R=\lceil C_R\log w\rceil\) bounds the number of small blocks containing more than \(R\) primes above \(\sqrt n\) by
\[
 O\!\left(\frac{n}{B}(\log w)^{-C_R\log w}\right)
 =\frac{n}{w^{(C_R-o(1))\log\log w}}.
\]
Choosing \(C_R\) large relative to the constant in \(W=w^{\Theta(\log\log w)}\) again ensures that testing all failed large blocks with AKS takes \(o(n/w)\) time.

In the convolution stage of Section~\ref{sec:conv}, the forward vertical transforms and horizontal transforms remain \(o(n/w)\), since \(\log B=\Theta(\log w)\) still yields \(\rho(B)/B=\exp(-\Theta(\log w/\log\log w))\). For the vertical interpolation of a single level, there are \(O(JS)\) channels of length \(L=\Theta(n/(Ww))\). Evaluating the two length-\(L\) convolutions per channel over \(K\) by Cantor--Kaltofen multiplication \cite{ck} takes \(O(L\log L\log\log L)=O(Lw\log w)\) word operations per channel. Summing over all \(O(JS)\) channels and across all \(O(\log w)\) recursion levels of the restricted difference \(a^2-2b^2\) gives a total inverse-transform cost of
\[
 O\!\left(\log w\cdot JS\cdot Lw\log w\right)
 =O\!\left(\frac{n}{w}\cdot\frac{S}{B}\cdot w(\log w)^2\right)
 =O\!\left(\frac{n}{w}(\log w)^7\right)
 =O\!\left(\frac{n}{\log n}(\log\log n)^7\right),
\]
using \(S=O((\log w)^2)\) and \(w/B=O((\log w)^3)\). All transpose, counting, decoding, and toggle costs are \(O(n/w)\), which establishes the alternative \(O((n/\log n)(\log\log n)^7)\) bound up to \(n\).

\paragraph{Generating the first \(k\) primes and constant-delay streaming.}
By the prime number theorem, the \(k\)-th prime satisfies \(p_k=\Theta(k\log k)\). Running the bounded algorithm on successive powers of two \(N=2^j\) and retaining only the primes in each new dyadic interval \((N/2,N]\) up to the interval containing \(p_k\) produces a geometric series of running times totaling \(O(k)\), or \(O(k(\log\log k)^7)\) under the classical multiplication alternative.

We obtain worst-case \(O(1)\) delay between outputs by de-amortizing the dyadic phases using algorithm-owned buffers. For a requested \(k\), the machine word length is \(\Theta(\log k)\), and the subroutines for smaller dyadic thresholds \(N\) operate on the corresponding smaller effective word lengths \(\Theta(\log N)\) within the machine words, reusing buffers and scratch arrays across rounds. After a fixed initial table handles constant-sized inputs, suppose at the start of phase \(N\) that the primes in \((N/2,N]\) are stored in an output buffer. Because \((N/2,N]\) contains \(\Theta(N/\log N)\) primes and the bounded algorithm up to \(2N\) takes \(O(N/\log N)\) worst-case word operations, we execute a fixed constant number of operations of the sieve up to \(2N\) each time a prime from \((N/2,N]\) is emitted, keeping only the newly generated primes in \((N,2N]\). The buffer for \((N,2N]\) is therefore completely populated before the buffer for \((N/2,N]\) is drained, guaranteeing \(O(1)\) worst-case delay per prime.

\appendix
\section{Uniform characteristic-two multiplication}\label{app:uniform}
Theorem~7.1 of \cite{fft} proves the existence of division-free formal convolution circuits over \(\F_2\) of size \(O_\alpha(L(\log L)^\alpha)\) for every fixed \(\alpha>1/2\). That theorem statement bounds arithmetic circuit size alone and does not specify the deterministic time required to construct the wiring and emit the gate list. Here we show that the positive-characteristic packing, occupied-workspace synchronization, and fixed-prime-radix indexed shear kernel of \cite{fft} can be assembled deterministically in \(O(L\polylog L)\) word operations.

\begin{lemma}\label{lem:uniform}
For every \(L\ge 2\), a deterministic word-RAM procedure operating on \(O(\log L)\)-bit words constructs in \(O(L\polylog L)\) word operations a topologically ordered, division-free formal convolution circuit over \(\F_2\) of size \(O(L(\log L)^{5/8})\) using only \(\F_2\) constants.
\end{lemma}

\begin{proof}
Write \(T=\lceil\log_2 L\rceil\) and handle bounded sizes \(L\) directly by schoolbook convolution. Fix a smooth prime-selection threshold \(B=\Theta(T)\) (distinct from the small-block sieve parameter of the main text) and select the smooth shifted odd prime axes \(p_i\le B\) of \cite{fft} by deterministic trial division up to \(B\), requiring all prime factors of \(p_i-1\) to be at most \(B^{4/5}\). Let \(s\le 8B\) be the largest power of three at most \(8B\), and define the extension degree directly as
\[
 e=\operatorname{lcm}_i(p_i-1)\,\varphi(s),
\]
rather than searching for the minimal degree of a primitive full root. By the shifted-prime supply estimate in \cite{fft}, for a sufficiently large fixed constant \(C\) and all large \(L\), the product of all admissible primes up to \(B=CT\) exceeds \(L^2\). Because every prime power dividing \(\operatorname{lcm}_i(p_i-1)\) has base at most \(B^{4/5}\) and value at most \(B\), counting prime powers in the least common multiple gives \(\log e=O(T^{4/5}\log T)\), so \(e=L^{o(1)}\). Deterministic trial enumeration up to \(B\) therefore finds enough admissible primes that the prefix product below does not exhaust the list and has a next admissible prime factor at most \(B\). We choose the cyclic grid volume \(N=\prod_{i\le k}p_i\) as the longest prefix product satisfying \(eN\le L/B\), which ensures \(eN\in(L/B^2,L/B]\). Because \(eN\in(L/B^2,L/B]\), we can choose an integer truncation length \(r\in[8B,9B^2]\) so that
\[
 8L\le erN\le 9L,
\]
which gives \(\log(O(er))=O(T^{4/5}\log T)\).

We construct \(E=\F_{2^e}\) deterministically by Shoup's algorithm \cite{shoup} in \(\poly(e)\) time. For each required odd order \(m\in\{p_1,\ldots,p_k,s\}\), the definition of \(e\) gives \((p_i-1)\mid e\) and \(\varphi(s)\mid e\); by Fermat's little theorem and Euler's theorem we obtain \(m\mid(2^e-1)\), so the squarefree polynomial \(X^m-1\in\F_2[X]\) splits completely in \(E\). For each element \(a\) in an \(\F_2\)-basis of \(E\), we form \(\operatorname{Tr}_{E/\F_2}(aX)\bmod(X^m-1)=\sum_{j=0}^{e-1}(aX)^{2^j}\bmod(X^m-1)\) by repeated squaring modulo \(X^m-1\) and take greatest common divisors with the resulting degree-\(<m\) polynomials to split \(X^m-1\). Because the trace pairing on \(E\) is nondegenerate, these splittings isolate every root of \(X^m-1\) in \(\poly(e,B)\) operations. For a prime \(m=p_i\), any root other than \(1\) has exact order \(p_i\). For the three-power \(m=s\), a root \(\zeta\) has exact order \(s\) if and only if \(\zeta^{s/3}\ne 1\). All field construction and root-finding setup therefore takes \(\poly(e,B)=L^{o(1)}\) word operations. Any polynomial generator basis of \(E=\F_2[X]/(f(X))\) suffices for the half-radix \((e,r,N)\) packing of \cite{fft}. Setting the half-radices \(E_0=\lceil e/2\rceil\), \(R_0=\lceil r/2\rceil\), and \(U_0=\lceil N/2\rceil\), each input coefficient at index \(a+E_0 b+E_0 R_0 j\) with \(0\le a<E_0\), \(0\le b<R_0\), and \(0\le j<U_0\) is placed at basis degree \(a\), exponent \(b\) in \(z\), and cyclic coordinate \(j\). Because occupied exponents add without wrap-around in the polynomial basis, the variable \(z\), and the cyclic axis of length \(N\), the cyclic convolution of length \(N\) over \(E[z]/(z^r)\) recovers all unreduced product terms, and gathering output triples \((a,b,j)\) back to their target index \(a+E_0 b+E_0 R_0 j\) by \(\F_2\) additions takes \(O(erN)\) gates and generation time. By the Chinese remainder theorem on the coprime odd lengths \(p_i\), this cyclic transform is a tensor product of short prime-length transforms over \(E[z]/(z^r)\). The circuit performs two forward multi-axis transforms on the packed inputs, \(N\) pointwise polynomial multiplications modulo \(z^r\) in \(E[z]/(z^r)\), and one inverse multi-axis transform. Everything takes place in characteristic two without \(p_i-1\) Fourier transforms.

Following the workspace-restoration schedule of \cite{fft}, we partition the prime axes \(p_i\) into groups of bounded size. Each group has total volume \(B^{O(1)}\), and we precompute its local permutation tables, geometric Newton/Toeplitz decompositions, local monomial scalars in \(E\), and local shear block partitions in \(\poly(e,B)=L^{o(1)}\) time, where each prime axis \(p\le B\) uses a radix-three auxiliary transform whose length is the least power of three at least \(2p\) (hence less than \(6p\le 6B\)), with roots of unity supplied by powers of the primitive root of order \(s\le 8B\). Synchronizing the borrowed workspace across groups yields \(O(\log B)=O(\log T)\) alternating monomial-scaling and binary-shear layers, each operating on an occupied workspace of volume \(O(N)\) registers over \(E[z]/(z^r)\). For the Chinese remainder address permutations and mixed-radix unpackings, we traverse the group product tree and carry additive positional offsets from parent to child while omitting singleton dimensions, enumerating each position-address pair in \(O(1)\) index operations per register and emitting its \(er\) base-field wire coordinates in \(O(erN)\) total time per pass.

In each synchronized shear layer, every global shear block is the Cartesian product of one local block chosen from each axis group. To emit the shear gates without scanning all \(O(T/\log T)\) groups at every block or testing coordinates one by one, we enumerate tuples of local block labels across the groups rather than raw coordinate tuples. Fixed singleton-label offsets are folded into the layer setup, and during the depth-first traversal of block-label tuples we carry the input and output base addresses by adding local block offsets and maintain a stack of the active nonsingleton group factors. A global block of size \(2^d\) has at most \(d\le\log_2(O(N))\) active nonsingleton factors on the stack. Single-choice block-label groups whose chosen block is internally nonsingleton are retained in a fixed active list, and inside each global block of size \(2^d\) we run an inner prefix depth-first traversal over only the active nonsingleton factors, extending the carried address offset by one local relative offset per tree edge in \(O(2^d)\) total time without scanning singleton factors or performing per-index digit parsing. Across all global blocks in a layer, the block sizes \(2^d\) sum to the occupied workspace volume \(O(N)\). To emit the gates of a \(2^d\)-point binary unit shear on each of the \(er\) base-field coordinates, we fix \(1/2<\beta<5/8\) and apply the fixed characteristic-two radix-three shear factorization of \cite{fft}. Its finite matrix identity lives in a fixed constant-degree extension of \(\F_2\) independent of \(L\) and \(E\), so we hardwire the constant template and expand the fixed radix-three indexed kernel directly into \(\F_2\) linear gates on the wire labels in linear index order. For a block of size \(2^d\), this emits \(O(2^d(1+d)^\beta)\) gates per base-field coordinate in the same number of word operations. Summing over all global blocks in the \(O(\log T)\) layers and all \(er\) coordinates per register gives \(O(erN(1+\log T)T^\beta)=O(L(1+\log T)T^\beta)\) gates and generation work.

For the monomial layers, each register in \(E[z]/(z^r)\) is scaled coordinatewise across all \(r\) coefficients in \(E\) by a product of local group scalars in \(E\). Instead of multiplying \(O(T)\) scalars in \(E\) from scratch at every register, we carry the partial products down the group prefix tree. The prefix tree has \(O(N)\) nodes, and at each node we emit a constant-input \(\F_2\) subcircuit that multiplies the parent scalar by the local group scalar in \(E=\F_2[X]/(f(X))\). Using the reciprocal polynomial of the fixed monic modulus \(f(X)\) (precomputed once in \(\poly(e)\) time), one multiplication in \(E\) reduces to three short \(\F_2\)-polynomial convolutions of length \(O(e)\). Across all \(O(N)\) tree nodes in a layer, emitting these constant-input scalar-multiplication subcircuits adds \(O(N)\) recursive short convolution calls of length \(O(e)\), whose total operand length \(O(Ne)\) is absorbed by the \(O(Ner)\) register-scaling calls. At the leaves of the prefix tree, each register scales its \(r\) coefficients in \(E\) by a wire-computed scalar in \(E\) using \(r\) multiplications in \(E\) (each reducing to three short convolutions of length \(O(e)\)), and in the middle of the transform the \(N\) registers perform pointwise polynomial multiplications modulo \(z^r\) in \(E[z]/(z^r)\). Each pointwise polynomial multiplication modulo \(z^r\) uses one two-dimensional stride-\((2e-1)\) packed convolution of length \(O(er)\) over \(\F_2\) followed by \(r\) modular reductions modulo \(f(X)\), where each row reduction uses a constant number of short convolutions of length \(O(e)\) via the precomputed reciprocal polynomial, giving total child operand length \(O(er)\) per register operation with only the packed product forming a single call of length \(O(er)\). The constant inputs to these subcircuits are literal \(0/1\) constants from the local tables or wires already produced by the prefix-tree scalar subcircuits, and local field inversions occur only during the \(\poly(e,B)\) table setup. Each recursive child convolution of length \(s'\le O(er)\) is expanded inline at its topological position.

Let \(C(L)\) denote either the emitted gate count or the deterministic word-RAM generation time at length \(L\) on \(O(\log L)\)-bit words. Wire counters and register addresses fit in \(O(\log L)\) bits. Combining the \(L^{o(1)}\) local setup, the \(O(L(1+\log T)T^\beta)\) direct shear and wiring work across \(O(\log T)\) layers, and the recursive calls \(L_q\le s'=O(er)\) whose lengths sum to \(\sum_q L_q=O(L(1+\log T))\), we obtain
\[
 \frac{C(L)}{L}
 \le O\!\big((1+\log T)T^\beta\big)
 +\sum_q \frac{L_q}{L}\,\frac{C(L_q)}{L_q}.
\]
Because \(\log s'=O(T^{4/5}\log T)\) and \(\beta<5/8\), we have
\[
 (1+\log T)(\log s')^{5/8}
 =O\!\big((1+\log T)T^{1/2}(\log T)^{5/8}\big)
 =o(T^{5/8}).
\]
For all \(L\) above a fixed threshold, the child sum contracts strictly against \(T^{5/8}\), so induction on \(L\) closes both the gate count and the generation time at \(O(LT^{5/8})=O(L(\log L)^{5/8})\), which is in particular \(O(L\polylog L)\).

Because every emitted gate is an \(\F_2\) addition or multiplication and all algebraic reductions hold as formal polynomial identities without using \(x^2=x\), extending scalars along \(\F_2\hookrightarrow K\) preserves the formal convolution over the field \(K\) of Section~\ref{sec:conv}. Generating the circuit once per required transform length \(L\) and sharing it across all \(O(JS)\) channels yields the complexity claimed in Section~\ref{sec:conv}.
\end{proof}

\bibliographystyle{plain}
\bibliography{first-k-primes-unconditional}
\end{document}